\documentclass[11pt,a4paper]{article}
\usepackage[T1]{fontenc}
\usepackage[utf8]{inputenc}
\usepackage{lmodern}
\usepackage[margin=1in]{geometry}
\usepackage{amsmath,amssymb,amsthm,mathtools}
\usepackage{microtype,graphicx,enumitem}
\usepackage{xcolor,caption,needspace}
\usepackage{hyperref}
\hypersetup{colorlinks=true,linkcolor=blue!45!black,citecolor=blue!45!black,
 urlcolor=blue!45!black,pdftitle={Minimax Linear Recovery with Public and Private Communication under Concentrated Differential Privacy},
 pdfauthor={Qiushuang Liu and Ning Zhang},
 pdfsubject={Spectral minimax bounds under privacy and communication constraints},
 pdfkeywords={concentrated differential privacy, minimax recovery, communication constraints, ellipsoid covering, vector quantization}}
\setlist[itemize]{leftmargin=1.6em,itemsep=3pt,topsep=5pt}
\setlist[enumerate]{leftmargin=1.8em,itemsep=3pt,topsep=5pt}
\allowdisplaybreaks[1]
\numberwithin{equation}{section}
\newtheorem{theorem}{Theorem}[section]
\newtheorem{lemma}[theorem]{Lemma}
\newtheorem{proposition}[theorem]{Proposition}
\newtheorem{corollary}[theorem]{Corollary}
\theoremstyle{definition}

\theoremstyle{remark}
\newtheorem{remark}[theorem]{Remark}
\newcommand{\R}{\mathbb R}
\newcommand{\E}{\mathbb E}

\newcommand{\B}{\mathbb B}
\newcommand{\Dstar}{\mathcal D_A^\star}
\newcommand{\Hfun}{\mathsf H_\tau}
\newcommand{\Ffun}{\mathsf F_w}
\newcommand{\Tfun}{\mathsf T}
\newcommand{\Pfun}{\mathsf P}
\newcommand{\diag}{\operatorname{diag}}
\newcommand{\rank}{\operatorname{rank}}
\newcommand{\KL}{D_{\mathrm{KL}}}
\newcommand{\TV}{\operatorname{TV}}
\newcommand{\norm}[1]{\left\lVert#1\right\rVert}
\newcommand{\ceil}[1]{\left\lceil#1\right\rceil}
\newcommand{\floor}[1]{\left\lfloor#1\right\rfloor}
\newcommand{\clip}{\operatorname{clip}}
\newcommand{\dist}{\operatorname{dist}}

\title{\LARGE\bfseries Minimax Linear Recovery with\\
Public and Private Communication under\\
Concentrated Differential Privacy}
\author{Qiushuang Liu \and Ning Zhang}
\date{}
\begin{document}
\maketitle
\vspace{-1.5em}

\begin{abstract}
An encoder observes a vector $s$ and sends a public message and a private
message to a decoder that estimates $As$ for a fixed matrix $A$. Each
message has its own bit budget. The public message and any shared public
randomness together satisfy $\rho$-zero-concentrated differential privacy. We measure
worst-case expected squared error on a Euclidean ball and require privacy
on the whole input space. For $0<\rho\le1/4$, we determine the minimax
risk up to absolute constants for all singular values of $A$ and all
pairs of nonnegative integer budgets. The rate is the larger of two terms.
The first is the squared resolution of the task ellipsoid at the total
bit budget. The second is a capped energy sum over the singular directions
after reverse water filling at the private bit budget.
For the lower bound, we choose a product prior by solving a spectral
allocation problem. For the upper bound, we quantize a public estimate
in the metric given by this allocation, then send a private correction.
For fixed problem parameters, the minimum cost as the target error $E$ tends to zero is
$(c_s d/2)\log_2(1/E)+O(1)$, where $c_s$ is the cost per private bit
and $d$ is the rank of $A$. A bounded public budget suffices to attain
this leading term. Finite probability tables and a fixed number of random
bits suffice for the same risk rate and privacy guarantee.
\end{abstract}

\section{Introduction}

Suppose an encoder knows a vector $s$ and a decoder wants to recover
$As$ for a fixed public matrix $A$. The encoder can send up to $B_p$ bits
publicly and up to $B_s$ bits over a private link. An observer sees the
public message and any shared public randomness. This view must satisfy
zero-concentrated differential privacy (zCDP) in the sense of Bun and
Steinke~\cite{bunsteinke}. The decoder sees both messages. How does
its worst-case squared error depend on the two budgets and on $A$?

Write $R$ for the radius of the input ball and $\Delta$ for the
adjacency radius. Let $w_i$ be the positive squared singular values
of $A$ in decreasing order. For a budget of $B$ bits, let $\theta_B$ be
the reverse-water-filling level defined in Section~\ref{sec:model}, and
put $h_i(B)=\min\{w_i,\theta_B\}$. With $\tau^2=\Delta^2/(2\rho)$,
our risk bound takes the form
\[
 \Xi(B_s,B_p)=\max\left\{
 R^2\theta_{B_s+B_p},\;
 \max_{\substack{0\le v_i\le\tau^2\\\sum_i v_i\le R^2}}
       \sum_i v_i h_i(B_s)\right\}.
\]
For $0<\rho\le1/4$, the minimax risk lies between two absolute
constant multiples of $\Xi$.

The first term is the squared resolution of the ellipsoid
$A\mathbb B_R^n$ at the combined rate. The second term comes from
the limit on what the public view can reveal about each coordinate.
For $w_i=1/i$, $B_s=0$ and $R^2\ge d\tau^2$, where $d$ is the rank of $A$,
this term is $\tau^2\sum_{i=1}^d 1/i$. The largest of the prefix terms
$m(\prod_{i=1}^m w_i)^{1/m}$ stays bounded as $d$ grows.

In the lower bound we put a product prior on a box inside the input
ball. The side lengths come from a saddle point that allocates energy
across all coordinates against a single private bit budget, so the bound
has no factor for the number of spectral blocks. In the
upper bound we use the same bit allocation to choose the metric for
quantizing a public estimate. Once the public index is known, the
encoder sends a private index for the remaining error. The two codebook sizes are at most $2^{B_p}$ and $2^{B_s}$, respectively.

\subsection{Related work}

Chen, Kairouz, and \"Ozg\"ur~\cite{chen2023} study how privacy and
communication limit distributed mean and frequency estimation under local
differential privacy. They consider both empirical and statistical
estimation. In our model one encoder knows the full input, and the two
messages reach different audiences. Benammar and Zaidi~\cite{benammar2017}
use a public description and a private refinement in lossy source coding
with an equivocation constraint. Their rates are asymptotic for a
discrete memoryless source. Here the budgets apply to a single input,
and recovery must be accurate throughout a Euclidean ball. Girgis et
al.~\cite{girgis2020} study successive privacy refinement and the use of
shared keys for recovery. Their result on individual recovery allows
arbitrary inputs from a finite alphabet under pure local privacy.
We charge for each private bit sent and assume no shared secret key.
Andersson et al.~\cite{andersson2025} use correlated noise for releases
at several privacy levels, without separate message-length constraints.

The total-rate term is familiar from the geometry of ellipsoids.
The entropy estimates of Gordon, K\"onig, and Sch\"utt~\cite{gordon1987}
give $R^2\theta_B$, up to absolute factors, as the squared covering
radius with $2^B$ centers. Dumer, Pinsker, and Prelov~\cite{dumer2004}
study Euclidean ellipsoid coverings in more detail. We use an explicit
count of centers to meet each message budget, and an information bound
to cover randomized procedures with expected loss. Reverse water
filling also appears in quantization and rate-distortion theory.
Zhu and Lafferty~\cite{zhu2018} study quantized minimax estimation over
Sobolev ellipsoids when observations have Gaussian noise and storage is
limited. Our encoder observes $s$ exactly and chooses how much to disclose.

Hardt and Talwar~\cite{hardt2010} relate the accuracy of private linear
queries to convex geometry under pure differential privacy and $\ell_1$
adjacency. Nikolov, Talwar, and Zhang~\cite{nikolov2016} give geometric
mechanisms and bounds for linear queries. Nikolov and Tang~\cite{nikolov2024}
optimize Gaussian mechanisms and prove bounds for unbiased estimation.
Boedihardjo, Strohmer, and Vershynin~\cite{boedihardjo2024} study geometric
bounds under pure metric privacy. We use Euclidean adjacency and impose
zCDP on the full public view. Our risk bounds allow biased and nonlinear
procedures with finite message alphabets.

Duchi and Rogers~\cite{duchirogers2019} use communication complexity to bound
estimation error under several forms of local privacy, including approximate
and R\'enyi privacy. Sarwate and Sankar~\cite{sarwate2014} give
rate-distortion bounds for locally private releases on finite alphabets.
Cairney-Leeming, Bombari, and Mondelli~\cite{cairney2026} use zCDP and
rate-distortion bounds to study recovery of a training record when the other
records are known. In our converse, a coordinatewise bound on public
information leaves a conditional information budget for the private
message. On the quantization side, Pierce-type inequalities bound distortion
in terms of moments~\cite{luschgypages2008}. We need one residual codebook
that works for every distribution with the stated fourth-moment bound.

Shahmiri, Ling, and Li~\cite{shahmiri2023} construct a quantized Laplace
mechanism that protects privacy even when the decoder knows the shared
randomness. Liu et al.~\cite{liu2024} use Poisson private representation
to simulate mechanisms exactly and give privacy guarantees for the message
together with the shared randomness. Both works bound expected message
length. Hegazy et al.~\cite{hegazy2024} use layered quantizers to obtain
exact Gaussian or Laplace error. For bounded scalar inputs, their shifted
construction uses a finite message alphabet and continuous shared
randomness. Its privacy guarantees concern decoded or aggregated outputs
under the trust assumptions of that construction.

Balcer and Vadhan~\cite{balcervadhan2019} study differential privacy on
finite computers, and Canonne, Kamath, and Steinke~\cite{canonne2022} give
an exact discrete Gaussian mechanism. Our finite-table construction samples
the public index with a fixed number of random bits. It preserves zCDP
and the risk rate under both message budgets. Its storage and search costs
may be large.

\section{Model and main result}\label{sec:model}

\subsection{Input, public view and private message}

Fix $A\in\R^{p\times n}$ and $R,\Delta,\rho>0$. We measure error on
the ball $\B_R^n=\{s:\norm{s}_2\le R\}$. Privacy applies to all pairs
$s,s'\in\R^n$ with
\[
 s\sim s'\quad\Longleftrightarrow\quad\norm{s-s'}_2\le\Delta.
\]
The matrix and all mechanism parameters are fixed before the encoder sees $s$.

The encoder uses an input-independent public seed $C$ and sends a public
message $Y$ and a private message $Z$. The public view is $V=(C,Y)$.
For each seed value there are at most $2^{B_p}$ possible public labels.
The private alphabet has at most $2^{B_s}$ labels. Both budgets are
nonnegative integers. The labels can thus be sent in $B_p$ and $B_s$ bits. The
private message may depend on $s$, $Y$ and the encoder's random choices.
All auxiliary spaces are standard Borel, and all encoding and decoding
maps are measurable.

The authorized decoder observes $(V,Z)$ and may use independent local
randomness. The model allows fixed codebooks and public parameters.
If the encoder selects either from the input for public use, it must
include the description in $Y$. The decoder has no shared secret seed
or other uncharged input-dependent information. The reconstruction is private.

For $\alpha>1$, the R\'enyi divergence of order $\alpha$ is
\[
 D_\alpha(P\Vert Q)=\frac1{\alpha-1}
       \log\int\left(\frac{\mathrm dP}{\mathrm dQ}\right)^\alpha\mathrm dQ
\]
when $P\ll Q$, and $+\infty$ otherwise. We require
\begin{equation}\label{eq:zcdp}
 D_\alpha(P_{V\mid s}\Vert P_{V\mid s'})\le\alpha\rho
 \quad\text{for every }s\sim s'\text{ and every }\alpha>1.
\end{equation}
This bound applies to the joint law of $(C,Y)$. We do not require it
to hold conditionally for each value of $C$. The public budget counts
the data-dependent message $Y$. Any cost of generating or distributing
the shared seed is separate.

The minimax risk is
\begin{equation}\label{eq:minimax}
 \Dstar(B_s,B_p;\rho)
 =\inf_{M,\widehat z}\;\sup_{\norm s_2\le R}
          \E_s\norm{\widehat z(V,Z)-As}_2^2,
\end{equation}
where the infimum is over admissible mechanisms and decoders. The
expectation includes all their random choices. We use total squared
error and suppress $R$ and $\Delta$ in the notation.

If $A=0$, the zero reconstruction has zero risk. For $A\ne0$, let
$d=\rank A$ and write its compact singular value decomposition as
\[
 A=UD_\sigma V_A^\top,\qquad
 D_\sigma=\diag(\sigma_1,\ldots,\sigma_d),\qquad
 \sigma_1\ge\cdots\ge\sigma_d>0 .
\]
Given a mechanism for $D_\sigma$, apply it to $x=V_A^\top s$ and
multiply the reconstruction by $U$. The first map is a contraction and
the second is an isometry, so this gives a mechanism for $A$ with the
same privacy bound and at most the same worst-case risk. For the reverse
inequality, restrict a mechanism for $A$ to inputs $s=V_Ax$ and multiply
its output by $U^\top$. This preserves adjacency and can only decrease
squared error. The two minimax risks are equal, including for randomized
and nonlinear mechanisms.

We use $\norm\cdot$ for the Euclidean norm, $\log$ for the natural
logarithm and $\log_2$ for the base-two logarithm. We measure mutual
information in nats.

\subsection{A spectral expression for the risk}

Set $w_i=\sigma_i^2$ and $\tau^2=\Delta^2/(2\rho)$. For $t>0$, let
\begin{equation}\label{eq:water-definition}
 \Ffun(t)=\frac12\sum_{i=1}^d\log_2^+(w_i/t),
 \qquad \log_2^+u=\max\{0,\log_2u\}.
\end{equation}
On $(0,w_1]$, $\Ffun$ decreases continuously and strictly from
$+\infty$ to $0$. For $B>0$, let $\theta_B$ be the unique solution of
$\Ffun(\theta_B)=B$. Set $\theta_0=w_1$ and write
\begin{equation}\label{eq:effective-spectrum}
 h_i(B)=\min\{w_i,\theta_B\}.
\end{equation}
For nonnegative weights $h=(h_i)_{i=1}^d$, define
\begin{equation}\label{eq:capped-energy}
 \Hfun(h)=\max\left\{\sum_i v_ih_i:
                   0\le v_i\le\tau^2,\ \sum_i v_i\le R^2\right\}.
\end{equation}
For $h_1\ge\cdots\ge h_d$, put $k=\min\{d,\floor{R^2/\tau^2}\}$ and
$h_{d+1}=0$. Moving energy from a smaller weight to a larger one up to
its cap never decreases the sum. Filling in this order gives
\begin{equation}\label{eq:greedy-energy}
 \Hfun(h)=\tau^2\sum_{i=1}^k h_i+(R^2-k\tau^2)h_{k+1}.
\end{equation}
The two terms in the risk bound are
\begin{equation}\label{eq:proxy}
 \Tfun(B)=R^2\theta_B,\qquad
 \Pfun(B)=\Hfun(h(B)),\qquad
 \Xi(B_s,B_p)=\max\{\Tfun(B_s+B_p),\Pfun(B_s)\}.
\end{equation}

\begin{theorem}[Uniform spectral minimax bounds]\label{thm:main}
Let $A\ne0$, $R,\Delta>0$ and $0<\rho\le1/4$. For all nonnegative
integers $B_s,B_p$,
\begin{equation}\label{eq:main}
 c_\star\Xi(B_s,B_p)\le\Dstar(B_s,B_p;\rho)
                      \le C_\star\Xi(B_s,B_p),
\end{equation}
where one may take
\begin{equation}\label{eq:constants}
 c_\star=\frac2{\pi e}
    \exp\left[-2\left(\frac16+\frac1{\sqrt8}+\frac14\right)\right]
    >0.05,\qquad C_\star=54400.
\end{equation}
These constants are independent of the dimension, the singular values
and their condition number, $R$, $\Delta$ and both bit budgets. The
lower bound allows shared public randomness. A mechanism with fixed
finite codebooks and no shared seed gives the upper bound for every $\rho>0$.
\end{theorem}

Section~\ref{sec:lower} proves the lower bound. The construction in
Section~\ref{sec:upper} uses real numbers to allocate rates across
coordinates. The sizes of the resulting codebooks bound the number of bits actually sent.
The sharp constants in \eqref{eq:main} are unknown.

\subsection{Special cases and cumulative energy}

For $w_i=\sigma^2$ in every coordinate, \eqref{eq:proxy} becomes
\begin{equation}\label{eq:isotropic}
 \Xi=\sigma^2\max\left\{
 R^2 2^{-2(B_s+B_p)/d},\;
 \min\{R^2,d\tau^2\}2^{-2B_s/d}\right\}.
\end{equation}
For any spectrum, $h_i(B)\le\theta_B$ gives $\Pfun(B)\le\Tfun(B)$.
With no public message, $\Xi(B_s,0)=R^2\theta_{B_s}$. With no private
message,
\begin{equation}\label{eq:no-private}
 \Xi(0,B_p)=\max\{R^2\theta_{B_p},\Hfun(w)\}.
\end{equation}
If $R^2\le\tau^2$, all the energy can go to the first coordinate,
so $\Pfun(B)=R^2\theta_B$ and the risk order is independent of the
public budget. If $R^2\ge d\tau^2$, all coordinates can reach the cap and $\Pfun(B)=\tau^2\sum_i\min\{w_i,\theta_B\}$.

\begin{figure}[t]
\centering
\includegraphics[width=\textwidth]{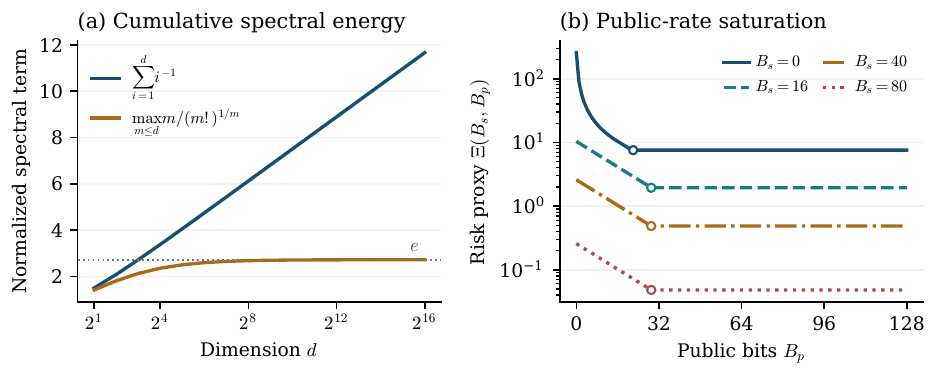}
\caption{Both panels use $w_i=1/i$. On the left, $R^2\ge d\tau^2$,
so $\Pfun(0)/\tau^2=\sum_{i=1}^d 1/i$. The local geometric term
$\max_{m\le d}m/(m!)^{1/m}$ stays below $e$. On the right,
$\Xi(B_s,B_p)$ is plotted against $B_p$ for four private budgets with
$d=24$, $R=16$, $\Delta=1$ and $\rho=1/4$. Each circle marks the
first integer public budget at which $\Xi$ reaches $\Pfun(B_s)$.}
\label{fig:tradeoffs}
\end{figure}

For $w_i=1/i$, $B_s=0$ and $R^2\ge d\tau^2$, the second term of
\eqref{eq:no-private} is $\tau^2\sum_{i=1}^d i^{-1}$. Figure~\ref{fig:tradeoffs} compares this harmonic sum with the following
bounded function of $d$, after removing the common factor $\tau^2$.
\[
 \max_{1\le m\le d}m\left(\prod_{i=1}^m\frac1i\right)^{1/m}
 =\max_{1\le m\le d}\frac{m}{(m!)^{1/m}}\le e.
\]
The inequality follows by integrating $\log x$ to get
$\log(m!)\ge m\log m-m$. The harmonic sum diverges, so its ratio to this geometric expression
grows without bound.

If $B_s=B_p=0$, the risk is exactly $R^2w_1$. To see this, let $v_1$
be a unit right singular vector for $\sigma_1$. Every reconstruction
$Z_0$ is independent of the input, even with a public seed. Its
average risk on $Rv_1$ and $-Rv_1$ is $\E\norm{Z_0}^2+R^2w_1$.
The zero reconstruction attains the bound.

\section{Spectral allocation and minimax lower bounds}\label{sec:lower}\label{sec:spectral}

\subsection{Reverse water filling and a spectral saddle point}

Keep $w_1\ge\cdots\ge w_d>0$ fixed. The allocation budgets in this
subsection may be real.

\begin{lemma}[Water-level identities]\label{lem:water}
For every $B\ge0$,
\begin{equation}\label{eq:prefix-water}
 \theta_B=\max_{1\le m\le d}
       \left(\prod_{i=1}^m w_i\right)^{1/m}2^{-2B/m},
 \qquad
 b_i^\star(B)=\frac12\log_2^+(w_i/\theta_B),
 \qquad \sum_i b_i^\star(B)=B.
\end{equation}
Allocating $B_p$ to the weights $h(B_s)$ gives the water level
$\theta_{B_s+B_p}$.
\end{lemma}

\begin{proof}
By the definition of $\theta_B$, the sum of the $b_i^\star(B)$ equals $B$ in \eqref{eq:water-definition}.
For each $m$,
\[
 \sum_{i\le m}\log_2(w_i/\theta_B)
 \le \sum_i\log_2^+(w_i/\theta_B)=2B.
\]
Thus each term in the maximum is at most $\theta_B$. For $B>0$,
equality holds when $m$ is the number of weights above $\theta_B$.
For $B=0$, take $m=1$.

For $0<t\le\theta_{B_s}$,
\[
 \log_2^+(w_i/t)=\log_2^+(w_i/\theta_{B_s})
       +\log_2^+\bigl(h_i(B_s)/t\bigr).
\]
Set $t=\theta_{B_s+B_p}$ and sum over $i$. The last terms sum to
$2B_p$, which determines the water level for $B_p>0$. If $B_p=0$,
the water level is $\max_i h_i(B_s)=\theta_{B_s}$ by definition.
\end{proof}

Write
\[
 \mathcal V=\left\{v\in[0,\tau^2]^d:\sum_i v_i\le R^2\right\},
 \qquad
 \mathcal B_B=\left\{b\in[0,\infty)^d:\sum_i b_i\le B\right\},
\]
and put $f(b,v)=\sum_i v_iw_i2^{-2b_i}$.

\begin{lemma}[Spectral saddle point]\label{lem:saddle}
For every $B\ge0$,
\begin{equation}\label{eq:saddle}
 \max_{v\in\mathcal V}\min_{b\in\mathcal B_B}f(b,v)
 =\min_{b\in\mathcal B_B}\max_{v\in\mathcal V}f(b,v)
 =\Pfun(B).
\end{equation}
The allocation $b^\star(B)$ in Lemma~\ref{lem:water} minimizes
$\max_{v\in\mathcal V}f(b,v)$.
\end{lemma}

\begin{proof}
If $B=0$, then $b=0$ is the only allocation. Take any $v^\star$
attaining $\Hfun(w)$ in \eqref{eq:capped-energy}.
Now let $B>0$, $J=\{i:w_i>\theta_B\}$ and $k=|J|$. We have $k\ge1$.
If $R^2\le k\tau^2$, set $v_i^\star=R^2/k$ on $J$ and zero elsewhere.
If $R^2>k\tau^2$, set $v_i^\star=\tau^2$ on $J$. Assign the remaining
energy to the other coordinates in decreasing order of $w_i$, stopping
when the energy runs out or all coordinates reach $\tau^2$.
At $b^\star=b^\star(B)$ the weights $w_i2^{-2b_i^\star}=h_i(B)$
equal $\theta_B$ on $J$ and are at most $\theta_B$ elsewhere.
By \eqref{eq:greedy-energy}, $v^\star$ maximizes $f(b^\star,v)$
with value $\Pfun(B)$.

On $J$, the products $v_i^\star h_i(B)$ have a common value $\lambda>0$.
Outside $J$, they are at most $\lambda$ and $b_i^\star=0$.
The derivative of $f(b,v^\star)$ with respect to $b_i$ at $b^\star$
is $-2(\log 2)v_i^\star h_i(B)$. Since $\sum_i b_i^\star=B$,
every $b\in\mathcal B_B$ satisfies
\[
 \nabla_b f(b^\star,v^\star)^\top(b-b^\star)
 \ge -2(\log 2)\lambda\left(\sum_i b_i-B\right)\ge0.
\]
By convexity in $b$, $b^\star$ minimizes $f(b,v^\star)$.
Together the two inequalities
$f(b^\star,v)\le f(b^\star,v^\star)\le f(b,v^\star)$ give \eqref{eq:saddle}.
\end{proof}

\subsection{Privacy along a Euclidean chain}

We work in the singular coordinates of Section~\ref{sec:model}, so the
task is to recover $D_\sigma x$. We use the following form of zCDP group
privacy~\cite{bunsteinke} to bound the information in the public view.

\begin{lemma}[A square-root triangle bound]\label{lem:triangle}\label{lem:chain}
Suppose $D_\alpha(P\Vert Q)\le\alpha r_1$ and
$D_\alpha(Q\Vert S)\le\alpha r_2$ for every $\alpha>1$, with $r_1,r_2\ge0$.
Then
\begin{equation}\label{eq:triangle}
 D_\alpha(P\Vert S)\le\alpha(\sqrt{r_1}+\sqrt{r_2})^2
 \qquad(\alpha>1).
\end{equation}
A $\rho$-zCDP kernel on $\R^d$ with adjacency radius $\Delta$ therefore satisfies
\begin{equation}\label{eq:chain-kl}
 \KL(P_{V\mid x}\Vert P_{V\mid x'})
 \le \rho\ceil{\norm{x-x'}/\Delta}^{\,2}.
\end{equation}
\end{lemma}

\begin{proof}
Finiteness of the divergences gives $P\ll Q\ll S$. Write $p,q,s$ for
densities with respect to a common dominating measure. For $\alpha>1$,
\[
 \exp\bigl((\alpha-1)D_\alpha(P\Vert S)\bigr)
 =\E_Q\bigl[(p/q)^\alpha(q/s)^{\alpha-1}\bigr].
\]
For $t>0$, apply H\"older's inequality with exponents $1+t$ and $1+1/t$.
The two factors involve the R\'enyi divergences of $P$ from $Q$ at order
$\alpha(1+t)$ and of $Q$ from $S$ at order $\alpha+(\alpha-1)/t$.
The assumed bounds give
\[
 D_\alpha(P\Vert S)
 \le\alpha(r_1+r_2)
      +\frac{r_1\alpha^2t}{\alpha-1}
      +\frac{r_2(\alpha-1)}{t}.
\]
For $r_1r_2>0$, take $t=(\alpha-1)\sqrt{r_2/r_1}/\alpha$.
If $r_1=0$ then $P=Q$, and if $r_2=0$ then $Q=S$.
This proves \eqref{eq:triangle} in all cases.

For $x\ne x'$, divide the segment from $x$ to $x'$ into
$\ceil{\norm{x-x'}/\Delta}$ equal steps. Each step has length at most
$\Delta$. Apply \eqref{eq:triangle} along this chain and let
$\alpha\downarrow1$ to get \eqref{eq:chain-kl}. For $x=x'$ both sides vanish.
\end{proof}

\subsection{A product prior and coordinate information}

Fix an admissible mechanism and decoder with finite worst-case risk.
For $v_i\ge0$ with $\sum_i v_i\le R^2$, take independent coordinates
$X_i$ uniform on $[-\sqrt{v_i},\sqrt{v_i}]$, setting $X_i=0$ when $v_i=0$.
Then $\norm{X}^2\le R^2$. Let $W$ consist of $(V,Z)$ and any independent
randomness used by the decoder. Write its $i$th reconstructed task
coordinate as $\sigma_i\widehat X_i$. With $D_i=\E(\widehat X_i-X_i)^2$,
the Bayes risk is $\sum_i w_iD_i$. Write $X_{<i}=(X_1,\ldots,X_{i-1})$.

\begin{lemma}[Coordinate information bound]\label{lem:box-information}
For each $i$,
\begin{equation}\label{eq:coordinate-information}
 D_i\ge\frac{2v_i}{\pi e}
       \exp\bigl\{-2I(X_i;W\mid X_{<i})\bigr\}.
\end{equation}
\end{lemma}

\begin{proof}
If $v_i=0$, the right side is zero. For $v_i>0$, independence gives
$h(X_i\mid X_{<i})=\log(2\sqrt{v_i})$.
Given $(W,X_{<i})$, a Gaussian of the same variance maximizes entropy.
Jensen's inequality and the mean-square optimality of the conditional
mean give
\[
 h(X_i\mid W,X_{<i})
 \le \tfrac12\log\!\left(2\pi e\,\E\operatorname{Var}(X_i\mid W,X_{<i})\right)
 \le \tfrac12\log(2\pi eD_i).
\]
Subtract this bound from $h(X_i\mid X_{<i})$ and exponentiate to get
\eqref{eq:coordinate-information}. The mutual information is finite by
the message bound \eqref{eq:total-information}.
\end{proof}

\subsection{Lower bound from the total bit budget}

The seed $C$ is independent of $X$. The decoder's local randomness
is independent of $(X,C,Y,Z)$. The two message sizes give
\begin{equation}\label{eq:total-information}
 I(X;W)=I(X;Y,Z\mid C)\le(B_s+B_p)\log 2.
\end{equation}
For $1\le m\le d$, take $v_i=R^2/m$ for $i\le m$ and zero for $i>m$.
With $r_i=I(X_i;W\mid X_{<i})/\log 2$, the chain rule gives
$\sum_i r_i\le B_s+B_p$. Lemma~\ref{lem:box-information} and the
arithmetic--geometric mean inequality give
\begin{align}
 \sum_i w_iD_i
 &\ge\frac{2R^2}{\pi e m}\sum_{i=1}^m w_i2^{-2r_i}\notag\\
 &\ge\frac{2R^2}{\pi e}
    \left(\prod_{i=1}^m w_i\right)^{1/m}2^{-2(B_s+B_p)/m}.
 \label{eq:total-prior}
\end{align}
The worst-case risk bounds each Bayes risk from above. Taking the
maximum over $m$ and using Lemma~\ref{lem:water} gives
\begin{equation}\label{eq:total-lower}
 \sup_{\norm{x}\le R}\E\norm{\widehat z-D_\sigma x}^2
 \ge\frac{2}{\pi e}\Tfun(B_s+B_p).
\end{equation}

\subsection{Lower bound from the private bit budget}

Take $v\in\mathcal V$ and put $a_i=\sqrt{v_i}\le\tau$. For a fixed
prefix $X_{<i}=u$, let $P_t^u$ be the law of $V$ when $X_i=t$ and the
later coordinates are drawn from their product law. The same product
law defines $P_0^u$. For each fixed value of the later coordinates,
changing $t$ to zero moves the input by $|t|$. By \eqref{eq:chain-kl}
and joint convexity of relative entropy,
\[
 \KL(P_t^u\Vert P_0^u)\le\rho\ceil{|t|/\Delta}^{\,2}.
\]
For $\overline P^u=\E_{X_i}P_{X_i}^u$, the chain rule for relative entropy gives
\[
 \E_{X_i}\KL(P_{X_i}^u\Vert P_0^u)
 =I(X_i;V\mid X_{<i}=u)+\KL(\overline P^u\Vert P_0^u).
\]
Drop the last term and average over $u$. Since $\E|X_i|=a_i/2$ and
$\E X_i^2=a_i^2/3$, the bound $\ceil{z}\le z+1$ for $z\ge0$ gives
\begin{align}
 I(X_i;V\mid X_{<i})
 &\le\rho\E\ceil{|X_i|/\Delta}^{\,2}\notag\\
 &\le\rho\left(\frac{a_i^2}{3\Delta^2}
                   +\frac{a_i}{\Delta}+1\right)\notag\\
 &\le\frac16+\sqrt{\rho/2}+\rho
 \le J_0:=\frac16+\frac1{\sqrt8}+\frac14 .
 \label{eq:public-information}
\end{align}
The last two inequalities use $a_i\le\Delta/\sqrt{2\rho}$ and
$0<\rho\le1/4$, respectively. The bound applies to the joint view $V=(C,Y)$.

Put $r_i^s=I(X_i;Z\mid V,X_{<i})/\log 2$. By the chain rule and the
size of the private alphabet,
\[
 \sum_i r_i^s=\frac{I(X;Z\mid V)}{\log 2}\le B_s,
 \qquad
 I(X_i;W\mid X_{<i})\le J_0+r_i^s\log 2.
\]
Lemma~\ref{lem:box-information} now gives
\[
 \sum_i w_iD_i\ge c_\star\sum_i v_iw_i2^{-2r_i^s},
 \qquad c_\star=\frac2{\pi e}e^{-2J_0}.
\]
Choose the prior $v=v^\star$ in the proof of Lemma~\ref{lem:saddle}
with $B=B_s$. This choice depends only on the problem parameters.
For every mechanism, $r^s\in\mathcal B_{B_s}$, so
\begin{equation}\label{eq:private-lower}
 \sup_{\norm{x}\le R}\E\norm{\widehat z-D_\sigma x}^2
 \ge c_\star f(r^s,v^\star)
 \ge c_\star f(b^\star,v^\star)
 =c_\star\Pfun(B_s).
\end{equation}
Both \eqref{eq:total-lower} and \eqref{eq:private-lower} hold for each
mechanism. Taking their maximum and then the infimum over mechanisms and
decoders proves the lower bound in Theorem~\ref{thm:main}.

\begin{remark}[Dependence on the privacy parameter]\label{rem:rho-range}
Keeping $\frac16+\sqrt{\rho/2}+\rho$ in \eqref{eq:public-information}
gives, for every $\rho>0$,
\[
 \Dstar(B_s,B_p;\rho)\ge
 \frac2{\pi e}\exp\{-\tfrac13-\sqrt{2\rho}-2\rho\}
 \Xi(B_s,B_p).
\]
Any fixed upper bound on $\rho$ therefore gives a positive lower constant
on that range.
\end{remark}

\section{Achievability by spectral residual quantization}\label{sec:upper}

The encoder uses a noisy estimate to choose the public codeword. It then
uses the private message to describe the error that remains. The private
budget determines the metric for the public quantizer.

\subsection{Two bounds for finite codebooks}

For $a_i>0$, let $E_a=\diag(a_1,\ldots,a_d)\mathbb B_1^d$.
Classical entropy estimates describe the covering radius of $E_a$ up to
constant factors~\cite{gordon1987,dumer2004}. We use the following
volume bound to count codewords.

\begin{lemma}[Ellipsoid covering]\label{lem:ellipsoid}
For each $t>0$, there is a finite set $\mathcal C\subset E_a$ such that
\begin{equation}\label{eq:ellipsoid-cover}
 |\mathcal C|\le\prod_{i=1}^d\max\{1,a_i/t\},
 \qquad
 \sup_{z\in E_a}\min_{c\in\mathcal C}\norm{z-c}^2\le20t^2.
\end{equation}
If $\max_i a_i\le2t$, the origin alone suffices.
\end{lemma}

\begin{proof}
Let $I=\{i:a_i>2t\}$. If $I$ is empty, every $z\in E_a$ satisfies
$\norm z\le\max_i a_i\le2t$. Otherwise, project $E_a$ onto the
coordinates in $I$ to get an ellipsoid $E_I$. Take a maximal
$4t$-separated set $\mathcal C_I$ in $E_I$. It is finite by compactness.
The open balls of radius $2t$ around its points are disjoint. Since
$2t\mathbb B_1^{|I|}\subset E_I$, these balls all lie in
$E_I+E_I=2E_I$. Comparing volumes gives
\[
 |\mathcal C_I|\,\operatorname{vol}(2t\mathbb B_1^{|I|})
 \le\operatorname{vol}(2E_I),
 \qquad
 |\mathcal C_I|\le\prod_{i\in I}\frac{a_i}{t}.
\]
Maximality gives a covering radius of at most $4t$ on $I$. Extend each center
by zero outside $I$ to obtain a point of $E_a$. For $z=\diag(a)u$ with
$\norm u\le1$, the omitted coordinates contribute at most
\[
 \sum_{i\notin I}z_i^2\le4t^2\sum_{i\notin I}u_i^2\le4t^2.
\]
The two squared errors add to at most $16t^2+4t^2$. The extra factors
in the product in \eqref{eq:ellipsoid-cover} are all at least one.
\end{proof}

Pierce-type inequalities bound quantization error in terms of moments
\cite{luschgypages2008}. Here we need one codebook for all distributions
with a given fourth-moment bound, measured before a diagonal rescaling.

\begin{lemma}[Quantization under a fourth-moment bound]
\label{lem:residual-codebook}
Let $L=\diag(\ell_1,\ldots,\ell_d)$, where $\ell_i\ge1$ and
$\prod_i\ell_i\le N$ for an integer $N\ge1$. For each $a>0$, there
is a set $\mathcal C_s\subset\R^d$ that depends only on $L,a,N$, has
at most $N$ points, and satisfies
\begin{equation}\label{eq:residual-quantizer}
 \E\min_{c\in\mathcal C_s}\norm{LW-c}^2\le1360a^2
 \quad\text{whenever}\quad \E\norm W^4\le a^4.
\end{equation}
\end{lemma}

\begin{proof}
For each integer $j\ge0$, cover $L\mathbb B_{2^j a}^d$ at scale
$t_j=2a\,4^j$ as in Lemma~\ref{lem:ellipsoid}. The coordinates used
in the volume estimate are $I_j=\{i:\ell_i>4\cdot2^j\}$. If $I_j$
is nonempty, that estimate gives a codebook $\mathcal C_j$ with
\[
 |\mathcal C_j|\le\prod_{i\in I_j}\frac{\ell_i}{2^{j+1}}
 \le\frac{N}{2^{j+1}}.
\]
The last bound uses $\ell_i\ge1$ on the omitted coordinates and
$|I_j|\ge1$. Only finitely many $I_j$ are nonempty, so
\[
 \left|\bigcup_{j:I_j\ne\varnothing}\mathcal C_j\right|
 \le\sum_{j:I_j\ne\varnothing}|\mathcal C_j|
 <\sum_{j=0}^\infty\frac{N}{2^{j+1}}=N.
\]
Adjoin the origin to this union to form $\mathcal C_s$. The origin
serves as the center at every level with $I_j=\varnothing$.

For $\norm w\le a$, the cover at level zero gives squared error at
most $20t_0^2=80a^2$. For $2^{j-1}a<\norm w\le2^ja$, $j\ge1$,
the cover at level $j$ gives
\[
 \min_{c\in\mathcal C_s}\norm{Lw-c}^2
 \le20t_j^2=80a^2\,16^j\le1280\frac{\norm w^4}{a^2}.
\]
The error is therefore at most $80a^2+1280\norm w^4/a^2$ for every
$w$. Taking expectations gives \eqref{eq:residual-quantizer}.
Throughout the construction we resolve ties by a fixed ordering of
each codebook, so the nearest-center maps are Borel measurable.
\end{proof}

\subsection{The noisy estimate}

Work in the singular coordinates of Section~\ref{sec:model}, where the
target is $D_\sigma x$ and $\norm x\le R$ for the risk bound. Set
\begin{equation}\label{eq:private-metric}
 h_i=h_i(B_s),\qquad D=\diag(\sqrt{h_i}),\qquad
 L=\diag(\ell_i),\qquad \ell_i=\sigma_i/\sqrt{h_i}.
\end{equation}
Then $LD=D_\sigma$, and the water-level equation gives
\begin{equation}\label{eq:metric-determinant}
 \ell_i\ge1,\qquad \prod_i\ell_i=2^{B_s}.
\end{equation}
Write $H=\Pfun(B_s)$, $T=\Tfun(B_s+B_p)$ and $\Xi=\max\{H,T\}$.

Let $k=\min\{d,\floor{R^2/\tau^2}\}$, and let $P_k$ project onto
the first $k$ coordinates. For $k\ge1$, draw $g\sim N(0,I_k)$ at
the encoder, extend $g$ by zeros to $\widetilde g\in\R^d$, and set
\begin{equation}\label{eq:internal-gaussian}
 u=P_kx+\tau\widetilde g.
\end{equation}
For adjacent $x,x'$ anywhere in $\R^d$ and each $\alpha>1$, the
Gaussian divergence formula on the first $k$ coordinates gives
\[
 D_\alpha(\mathcal L(u\mid x)\Vert\mathcal L(u\mid x'))
 =\frac{\alpha\norm{P_k(x-x')}^2}{2\tau^2}\le\alpha\rho.
\]
For $k=0$ set $u=0$, which also satisfies the privacy bound.

In the metric defined by $D$, the squared error splits into
\[
 \norm{D(u-x)}^2=S+Q,\qquad
 S=\tau^2\sum_{i\le k}h_i g_i^2,\qquad Q=\sum_{i>k}h_i x_i^2.
\]
Independence and the Gaussian fourth moment give
\[
 (\E S^2)^{1/2}
 =\tau^2\left[\left(\sum_{i\le k}h_i\right)^2
                  +2\sum_{i\le k}h_i^2\right]^{1/2}
 \le\sqrt3\,\tau^2\sum_{i\le k}h_i\le\sqrt3\,H.
\]
If $k<d$, \eqref{eq:greedy-energy} gives
\[
 H-R^2h_{k+1}=\tau^2\sum_{i\le k}(h_i-h_{k+1})\ge0.
\]
Thus $Q\le R^2h_{k+1}\le H$ on the utility ball. For $k=d$, $Q=0$.
The triangle inequality in $L^2$ gives
\begin{equation}\label{eq:gaussian-fourth}
 \left(\E\norm{D(u-x)}^4\right)^{1/2}\le(\sqrt3+1)H<3H.
\end{equation}
Let $z_p$ be the Euclidean projection of $Du$ onto
$E_p=D\mathbb B_R^d$. Since $Dx\in E_p$ and projection onto a closed
convex set is nonexpansive, $\norm{z_p-Dx}\le\norm{Du-Dx}$.

\subsection{The public and private messages}

The semiaxes of $E_p$ are $R\sqrt{h_i}$. Take
$t=R\sqrt{\theta_{B_s+B_p}}$ in Lemma~\ref{lem:ellipsoid}. By
Lemma~\ref{lem:water},
\[
 \prod_i\max\left\{1,\frac{R\sqrt{h_i}}{t}\right\}
 =2^{\mathsf F_{h(B_s)}(\theta_{B_s+B_p})}=2^{B_p}.
\]
The resulting codebook $\mathcal C_p$ has at most $2^{B_p}$ points
and squared covering radius at most $20T$. The encoder sends the public
index $Y$ of a center $c_p$ nearest to $z_p$. This index is a function
of $u$, so it satisfies $\rho$-zCDP. The construction uses no shared seed.

Set $W=Dx-c_p$. By the triangle inequality in $L^4$,
\eqref{eq:gaussian-fourth}, and the covering bound,
\begin{align}
 \left(\E\norm W^4\right)^{1/2}
 &\le\left(\sqrt{3H}+\sqrt{20T}\right)^2\notag\\
 &\le(\sqrt3+\sqrt{20})^2\Xi<40\Xi.
 \label{eq:residual-fourth}
\end{align}
Apply Lemma~\ref{lem:residual-codebook} with $a^2=40\Xi$ and
$N=2^{B_s}$, using \eqref{eq:metric-determinant}. The private message
$Z$ is the index of a center $c_s\in\mathcal C_s$ nearest to
\[
 LW=D_\sigma x-Lc_p.
\]
The encoder computes $Z$ from $x$ and $Y$ alone. The decoder returns
$Lc_p+c_s$ in singular coordinates, or $U(Lc_p+c_s)$ in the original
coordinates. Equation~\eqref{eq:residual-quantizer} gives
\[
 \sup_{\norm x\le R}\E\norm{LW-c_s}^2
 \le1360\cdot40\Xi=54400\Xi.
\]
Both codebooks depend only on the fixed parameters. If $B_s=0$,
$L=I$ and the private codebook can be $\{0\}$. If $B_p=0$, the
public codebook can be $\{0\}$. Projecting the output onto
$A\mathbb B_R^n$ can only reduce the loss on the utility ball.
This proves the upper bound of Theorem~\ref{thm:main} for every $\rho>0$.

\section{Communication requirements and cost}\label{sec:cost}

Assume the hypotheses of Theorem~\ref{thm:main}. For a target error
$E>0$, we first determine which budgets satisfy $\Xi(B_s,B_p)\le E$.

\subsection{Private and total bit requirements}

For $0\le u\le w_1$, put
\[
 \mathcal H(u)=\Hfun\bigl((\min\{w_i,u\})_{i=1}^d\bigr).
\]
By \eqref{eq:greedy-energy}, $\mathcal H$ is continuous and strictly
increasing on $[0,w_1]$. The first weight is $u$ and receives
$\min\{\tau^2,R^2\}>0$ units of energy, and all other weights are
nondecreasing in $u$. Define
\begin{align}
 b_{\rm all}(E)&=\Ffun(E/R^2),\label{eq:all-budget}\\
 u_E&=\max\{u\in[0,w_1]:\mathcal H(u)\le E\},\label{eq:inverse-energy}\\
 b_{\rm sec}(E)&=\Ffun(u_E).\label{eq:secret-budget}
\end{align}
Since $\mathcal H(0)=0$ and $E>0$, we have $u_E>0$.
The private requirement $b_{\rm sec}(E)$ is zero for
$E\ge\mathcal H(w_1)$, and the total requirement $b_{\rm all}(E)$ is
zero for $E\ge R^2w_1$. The bound $\mathcal H(u)\le R^2u$ gives
$b_{\rm sec}(E)\le b_{\rm all}(E)$.

\begin{proposition}[Exact proxy feasibility]\label{prop:feasibility}
For all real $B_s,B_p\ge0$,
\begin{equation}\label{eq:proxy-feasibility}
 \Xi(B_s,B_p)\le E
 \quad\Longleftrightarrow\quad
 B_s\ge b_{\rm sec}(E) \quad\text{and}\quad B_s+B_p\ge b_{\rm all}(E).
\end{equation}
\end{proposition}

\begin{proof}
The condition $\Pfun(B_s)\le E$ is equivalent to $\theta_{B_s}\le u_E$.
For $t>0$, $\theta_B\le t$ holds exactly when $B\ge\Ffun(t)$, including
the case $t\ge w_1$ where $\Ffun(t)=0$. Apply this rule with $t=u_E$
to the private budget and with $t=E/R^2$ to the total budget.
\end{proof}

For a sorted spectrum, Lemma~\ref{lem:water} gives
\[
 \log_2\theta_B=
 \max_{1\le m\le d}\frac{\sum_{i=1}^m\log_2w_i-2B}{m}.
\]
The piecewise linear formula \eqref{eq:greedy-energy} then gives the
inverse energy level $u_E$.

\subsection{Integer budgets and communication cost}

Let $c_s,c_p>0$ be the costs per private and public bit, respectively.
These prices count the bits sent by an encoder that already knows the
input. Computing the input in a distributed system, sharing the public
seed, and providing encryption, authentication or secure computation
may incur separate costs.
Define the minimum cost for the proxy by
\[
 \Psi_{\mathbb Z}(E)=\min_{\substack{B_s,B_p\in\mathbb Z_{\ge0}\\
                                  \Xi(B_s,B_p)\le E}}
                       (c_sB_s+c_pB_p).
\]
Let $\mathcal C^\star(E)$ be the infimum of the same cost over integer
budgets that admit a mechanism with risk at most $E$.

\begin{theorem}[Communication-cost bounds]\label{thm:cost}
For every $E>0$,
\begin{equation}\label{eq:proxy-cost}
 \Psi_{\mathbb Z}(E)=
 \begin{cases}
 c_p\ceil{b_{\rm all}(E)}+(c_s-c_p)\ceil{b_{\rm sec}(E)},&c_s\ge c_p,\\[2pt]
 c_s\ceil{b_{\rm all}(E)},&c_s<c_p.
 \end{cases}
\end{equation}
The minimum communication cost satisfies
\begin{equation}\label{eq:cost-sandwich}
 \Psi_{\mathbb Z}(E/c_\star)
 \le\mathcal C^\star(E)
 \le\Psi_{\mathbb Z}(E/C_\star).
\end{equation}
The upper and lower bounds differ by at most $c_sn_\star$, where
\begin{equation}\label{eq:cost-gap}
 n_\star=\ceil{\frac d2\log_2(C_\star/c_\star)}.
\end{equation}
\end{theorem}

\begin{proof}
Write $m=\ceil{b_{\rm all}(E)}$ and $k=\ceil{b_{\rm sec}(E)}$, so
$0\le k\le m$. If $c_s\ge c_p$, every feasible pair costs at least
$c_pm+(c_s-c_p)k$ by \eqref{eq:proxy-feasibility}. Taking $(B_s,B_p)=(k,m-k)$
gives equality. If $c_s<c_p$, the cost is at least $c_sm$, which
$(m,0)$ attains. This proves \eqref{eq:proxy-cost}.

Theorem~\ref{thm:main} gives $\Xi\le E/c_\star$ for any mechanism with
risk at most $E$. Conversely, for each pair with $\Xi\le E/C_\star$,
Section~\ref{sec:upper} constructs a mechanism with risk at most $E$.
Taking the least cost in each case gives \eqref{eq:cost-sandwich}.

For $u\ge0$, the prefix formula \eqref{eq:prefix-water} gives
$\theta_{B+u}\le 2^{-2u/d}\theta_B$, since $2^{-2u/m}\le 2^{-2u/d}$
for $m\le d$. For the private term, add $u/d$ to each coordinate
of the minimizing allocation in Lemma~\ref{lem:saddle}. This gives a
feasible allocation at $B+u$ and multiplies $f(b,v)$ by $2^{-2u/d}$
for every $v$. Thus
\[
 \Tfun(B+u)\le2^{-2u/d}\Tfun(B),\qquad
 \Pfun(B+u)\le2^{-2u/d}\Pfun(B).
\]
Adding $n_\star$ private bits to a minimizer at $E/c_\star$ reduces its
proxy error to at most $E/C_\star$ and costs $c_sn_\star$.
\end{proof}

\subsection{Public-rate saturation and the high-accuracy limit}

Fix an integer $B_s\ge0$. The proxy equals $\Pfun(B_s)$ exactly when
$R^2\theta_{B_s+B_p}\le\Pfun(B_s)$. The smallest integer $B_p$ with this
property is
\begin{equation}\label{eq:public-saturation}
 B_p^{\rm sat}(B_s)=
 \ceil{\Ffun\bigl(\Pfun(B_s)/R^2\bigr)}-B_s.
\end{equation}
This is nonnegative because $\Pfun(B_s)\le R^2\theta_{B_s}$.
Above this budget Theorem~\ref{thm:main} bounds the minimax risk between
$c_\star\Pfun(B_s)$ and $C_\star\Pfun(B_s)$.

\begin{corollary}[High-accuracy cost and bounded public communication]
\label{cor:high-accuracy}
Fix $A\ne0$, $R,\Delta,c_s,c_p>0$ and $0<\rho\le1/4$. Set
$E_{\rm ref}=R^2w_1$. Then
\begin{equation}\label{eq:high-accuracy}
 \mathcal C^\star(E)
 =\frac{c_s d}{2}\log_2\frac{E_{\rm ref}}{E}+O(1),
 \qquad E\downarrow0.
\end{equation}
A family of admissible mechanisms attains this cost up to $O(1)$ with
bounded public budgets.
\end{corollary}

\begin{proof}
Let $g=(\prod_i w_i)^{1/d}$ and $V_0=\min\{R^2,d\tau^2\}$. When
$\theta_B\le w_d$, all residual weights equal $\theta_B$. The water-level
equation and \eqref{eq:greedy-energy} give
\[
 \theta_B=g2^{-2B/d},\qquad \Pfun(B)=V_0\theta_B.
\]
For all sufficiently small $E$, both inverse budgets lie in this range, so
\begin{equation}\label{eq:high-budget-formulas}
 b_{\rm all}(E)=\frac d2\log_2\frac{R^2g}{E},
 \qquad
 b_{\rm sec}(E)=\frac d2\log_2\frac{V_0g}{E}.
\end{equation}
In both cases of \eqref{eq:proxy-cost}, the coefficient of $\log_2(1/E)$
is $c_sd/2$. Rounding the budgets changes the cost by $O(1)$, as does
rescaling $E$ by either constant in \eqref{eq:cost-sandwich}.
This gives \eqref{eq:high-accuracy}.

To construct a family with bounded public budgets, use the minimizing
pair from the proof of Theorem~\ref{thm:cost} at target $E/C_\star$.
If $c_s\ge c_p$, the difference of the two rounded budgets in
\eqref{eq:high-budget-formulas} gives a public budget equal to the
floor or ceiling of $(d/2)\log_2(R^2/V_0)$. If $c_s<c_p$, the chosen
public budget is zero. Section~\ref{sec:upper} supplies the mechanisms.
\end{proof}

If $c_s\le c_p$, any mechanism can send $(Y,Z)$ privately using at most
$B_s+B_p$ bits and leave only the independent seed $C$ public. The
decoder sees the same data, the public view has zero privacy divergence,
and the cost is at most $c_sB_s+c_pB_p$. Thus an all-private mechanism
can attain the same risk at no extra cost when the application has no
separate requirement for a public release.

\section{Finite-randomness realization}\label{sec:finite}

The encoder in Section~\ref{sec:upper} uses a Gaussian draw to choose
the public index. We replace this draw by a fixed number of random
bits. Related work treats privacy on finite computers and exact
discrete sampling~\cite{balcervadhan2019,canonne2022}.

\begin{theorem}[Finite tables and finitely many random bits]
\label{thm:finite-randomness}
Under the assumptions of Theorem~\ref{thm:main}, there is a mechanism
with budgets $B_s,B_p$ that samples the public message from a fixed
finite integer table. Sampling uses a fixed number of independent
uniform bits drawn at the encoder. The private index is a deterministic
function of the input and public index. The full public view satisfies
$\rho$-zCDP on $\R^n$. The risk is at most $500000\,\Xi(B_s,B_p)$,
and the authorized output takes values in a finite subset of $\mathbb Q^p$.
\end{theorem}

\begin{proof}
Write $x=V_A^\top s$, $\Xi=\Xi(B_s,B_p)>0$, and $M_0=R^2w_1$. Choose
\[
 0<\eta\le\min\left\{\frac{\Delta}{4},
                         \frac{\sqrt\Xi}{4\sigma_1}\right\}.
\]
Fix a finite $\eta$-net in $\mathbb B_R^d$. Project $x$ onto the ball,
then choose a nearest net point $q(x)$, using a fixed ordering to break
ties. The projection is nonexpansive. Thus for adjacent inputs,
\[
 \norm{q(x)-q(x')}\le\Delta+2\eta=:\Delta_0 .
\]
Use the construction of Section~\ref{sec:upper} at the net points with
$\rho_0=\rho/4$ and adjacency radius $\Delta_0$. Its noise variance
satisfies
\[
 \tau_0^2=\frac{\Delta_0^2}{2\rho_0}\le9\tau^2.
\]
The spectrum and the budgets fix the water levels. If $v$ is feasible
in \eqref{eq:capped-energy} with cap $\tau_0^2$, then $v/9$ is
feasible with cap $\tau^2$. The new value of the capped-energy term
is at most $9\Pfun(B_s)$ and the total-rate term is unchanged. The
risk at each net point is therefore at most $9\cdot54400\Xi$.

Project each reconstruction onto $A\mathbb B_R^n$. Both the target
at a net point and the projected reconstruction have norm at most
$\sqrt{M_0}$, so their squared distance is at most $4M_0$.
For every net point $q$ and public index $y$, use the private index
prescribed in Section~\ref{sec:upper}, including when $y$ has
probability zero at $q$. The loss at $(q,y)$ is now a fixed number
in $[0,4M_0]$.

Let $p_q$ be the law of the public index at $q$ on the common
alphabet of size $N_p\le2^{B_p}$. Choose
$0<\gamma\le\Xi/(8M_0)\le1/8$ and set
\[
 p'_q=(1-\gamma)p_q+\gamma\operatorname{Unif}(N_p).
\]
This changes the public index to a fresh uniform index with probability
$\gamma$, independently of the input. Post-processing preserves
$\rho_0$-zCDP, and every entry of $p'_q$ is at least $\gamma/N_p$.
With the private rule fixed above, the risk increases by at most
$4M_0\gamma\le\Xi/2$.

Set $\epsilon_0=\rho/16$. Choose an integer $J$ large enough that
\begin{equation}\label{eq:dyadic-resolution}
 2^{-J}\le\frac{\gamma}{N_p}(1-e^{-\epsilon_0}),\qquad
 \frac{N_p2^{-J}}2\le\frac{\Xi}{8M_0}.
\end{equation}
Apply the rounding rule of B\"ocherer and Geiger~\cite[Algorithm~1]{boecherergeiger2016}
to each row. Round each entry of $2^Jp'_q$ down, then add one to
the entries with the largest fractional parts until the row sums to
$2^J$. Break ties in the fixed alphabet order. Dividing the counts
by $2^J$ gives a row $\widetilde p_q$ with
\[
 |\widetilde p_q(y)-p'_q(y)|\le2^{-J},\qquad
 e^{-\epsilon_0}\le\frac{\widetilde p_q(y)}{p'_q(y)}
 \le2-e^{-\epsilon_0}\le e^{\epsilon_0}.
\]
The ratio bounds give $D_\alpha(\widetilde p_q\Vert p'_q)\le
\epsilon_0$ and the same bound in the reverse direction, for all
$\alpha>1$. For adjacent original inputs, put $q=q(x)$ and
$q'=q(x')$. Since $\norm{q-q'}\le\Delta_0$, the middle pair
$(p'_q,p'_{q'})$ satisfies the $\rho_0$-zCDP bound. Apply
Lemma~\ref{lem:triangle} along
$\widetilde p_q,p'_q,p'_{q'},\widetilde p_{q'}$ to get
\[
 D_\alpha(\widetilde p_q\Vert\widetilde p_{q'})
 \le\alpha\bigl(\sqrt{\epsilon_0}+\sqrt{\rho_0}
                    +\sqrt{\epsilon_0}\bigr)^2=\alpha\rho .
\]
The public view consists of the index alone. To sample it, use $J$
independent uniform bits as the binary digits of an integer in
$\{0,\ldots,2^J-1\}$ and locate it among the cumulative row counts.

Rounding also gives $\TV(\widetilde p_q,p'_q)\le N_p2^{-J}/2$. By
\eqref{eq:dyadic-resolution}, multiplying this by the loss bound
$4M_0$ gives a risk increase of at most $\Xi/2$. The risk at each
net point is now at most $(9\cdot54400+1)\Xi=489601\Xi$.
For $\norm x\le R$, the targets at $x$ and $q(x)$ differ by at
most $\sigma_1\eta\le\sqrt\Xi/4$. There are finitely many possible
reconstructions. Replace each by a rational vector in the original
output coordinates within distance $\sqrt\Xi/4$, without changing
the public index. The triangle inequality in $L^2$ bounds the final risk by
\[
 \left(\sqrt{489601}+\frac12\right)^2\Xi<500000\Xi .
\]
\end{proof}

\begin{remark}
The theorem leaves open the cost of constructing and storing the
net, codebooks, and tables, finding nearest centers, and reading real
inputs. An implementation can certify privacy by bounding the ideal
probabilities with rigorous error bounds or by checking the integer
tables directly. The proof uses probability ratios to control privacy and total variation
to control risk. It remains open whether structured spectra admit codebooks
with the same risk bounds and polynomial search time.
\end{remark}

\section{Privacy range and shared randomness}\label{sec:scope}

\subsection{Failure of the uniform lower bound for large \texorpdfstring{$\rho$}{rho}}

Remark~\ref{rem:rho-range} gives a positive lower comparison constant
for each fixed $\rho>0$. The following scalar example shows that the
constant cannot stay bounded away from zero as $\rho$ grows.

\begin{proposition}[Failure of a uniform lower bound]\label{prop:large-rho}
There is no constant $c>0$ for which
$\Dstar(B_s,B_p;\rho)\ge c\Xi(B_s,B_p)$ holds for every $\rho>0$
and every choice of the other model parameters.
\end{proposition}

\begin{proof}
Take $A=1$, $R=\Delta=1$, $B_s=0$, and set
\[
 B_p=\floor{\frac{\rho}{3\log 2}},\qquad N=2^{B_p}.
\]
Clip the input to $[-1,1]$ and take the index of the nearest of the $N$
equally spaced cell midpoints. Release this index with probability
$e^\rho/(e^\rho+N-1)$ and each other index with probability
$1/(e^\rho+N-1)$. The decoder returns the midpoint of the released
cell. For any two inputs the output likelihood ratio is at most
$e^\rho$, so $D_\alpha\le\rho\le\alpha\rho$ for every $\alpha>1$.
This gives $\rho$-zCDP on $\R$.

On $[-1,1]$ the squared error is at most $N^{-2}$ if the index is
correct and at most $4$ otherwise. The probability of a wrong index
is at most $Ne^{-\rho}$. Since $e^{\rho/3}/2\le N\le e^{\rho/3}$,
the risk of randomized response satisfies
\[
 D_{\rm RR}\le N^{-2}+4Ne^{-\rho}\le8e^{-2\rho/3}.
\]
For large enough $\rho$ we have $\tau^2=1/(2\rho)<1$ and
$N^{-2}\le1/(2\rho)$. Equation~\eqref{eq:isotropic} then gives
$\Xi=1/(2\rho)$. Thus $\Dstar/\Xi\le16\rho e^{-2\rho/3}\to0$.
\end{proof}

The optimal risk for growing $\rho$ remains open.

\subsection{A scalar quantizer with a public random sign}

\begin{proposition}[A two-phase scalar quantizer]\label{prop:two-phase}
Let $A=1$, $R>0$, $B_s\ge2$, $B_p=0$, and $M=2^{B_s}$. Set
$h=2R/(M-1)$. For an independent uniform public sign $C$, use the
reconstruction points
\[
 q_j(C)=\clip_{[-R,R]}(-R+jh+Ch/4),\qquad 0\le j<M.
\]
Sending a nearest-point index privately gives a $0$-zCDP mechanism with
\begin{equation}\label{eq:two-phase}
 \sup_{|x|\le R}\E_C\min_j|x-q_j(C)|^2
 =\frac{R^2}{2(M-1)^2}<\frac{R^2}{M^2}.
\end{equation}
The optimal worst-case risk of a deterministic $M$-point quantizer on
$[-R,R]$ is $R^2/M^2$.
\end{proposition}

\begin{proof}
The public view consists of the independent sign, so its law is the
same for every input. Put $t=(x+R)/h$. For the two infinite grids
with shifts $\pm1/4$, the mean squared error in units of $h^2$ is
\[
 f(t)=\tfrac12\dist(t-\tfrac14,\mathbb Z)^2
          +\tfrac12\dist(t+\tfrac14,\mathbb Z)^2.
\]
The function has period $1/2$. On $[-1/4,1/4]$, zero is a nearest
integer to both $t-1/4$ and $t+1/4$, so $f(t)=t^2+1/16\le1/8$.
For $0\le t\le M-1$, each of $t\pm1/4$ has a nearest integer in
$\{0,\ldots,M-1\}$. Restricting to these indices gives the same error,
and clipping can only reduce it. The risk is therefore at most $h^2/8$.

At $t=3/4$, the negative shift gives zero error. For the positive shift
the nearest points are $1/4$ and $5/4$, each at distance $1/2$.
Clipping leaves these distances unchanged for $M\ge4$. This gives
equality. For a deterministic quantizer with worst-case error radius $r$,
$M$ intervals of radius $r$ must cover an interval of length $2R$, so
$r\ge R/M$. The midpoints of $M$ equal cells attain $R/M$. Finally,
$M^2<2(M-1)^2$ for $M\ge4$, which proves the strict inequality.
\end{proof}

Distributing the sign would cost one public bit if the parties had to
transmit it. The sign is free under the shared-seed convention of Section~\ref{sec:model}.

\section*{Use of generative AI}
ChatGPT (OpenAI) was used for language refinement and consistency checks. The authors reviewed and verified all content and take full responsibility for the final manuscript.


\begin{thebibliography}{22}
\small
\setlength{\itemsep}{2.5pt}

\bibitem{andersson2025}
Joel Daniel Andersson, Lukas Retschmeier, Boel Nelson, and Rasmus Pagh.
Private lossless multiple release.
In \emph{Proceedings of the 42nd International Conference on Machine Learning},
volume 267 of \emph{Proceedings of Machine Learning Research},
pages 1534--1553, 2025.
\url{https://proceedings.mlr.press/v267/andersson25a.html}.

\bibitem{balcervadhan2019}
Victor Balcer and Salil Vadhan.
Differential privacy on finite computers.
\emph{Journal of Privacy and Confidentiality}, 9(2), 2019.
\href{https://doi.org/10.29012/jpc.679}{doi:10.29012/jpc.679}.

\bibitem{benammar2017}
Meryem Benammar and Abdellatif Zaidi.
Secure lossy source coding for some classes of helper and Gray--Wyner models.
arXiv:1701.03621, 2017.
\url{https://arxiv.org/abs/1701.03621}.

\bibitem{boecherergeiger2016}
Georg B\"ocherer and Bernhard C. Geiger.
Optimal quantization for distribution synthesis.
\emph{IEEE Transactions on Information Theory}, 62(11):6162--6172, 2016.
\href{https://doi.org/10.1109/TIT.2016.2610433}{doi:10.1109/TIT.2016.2610433}.

\bibitem{boedihardjo2024}
March Boedihardjo, Thomas Strohmer, and Roman Vershynin.
Metric geometry of the privacy-utility tradeoff.
arXiv:2405.00329, 2024.
\url{https://arxiv.org/abs/2405.00329}.

\bibitem{bunsteinke}
Mark Bun and Thomas Steinke.
Concentrated differential privacy: Simplifications, \mbox{extensions}, and lower bounds.
In \emph{Theory of Cryptography (TCC 2016-B)},
volume 9985 of \emph{Lecture Notes in Computer Science},
pages 635--658. Springer, 2016.
\href{https://doi.org/10.1007/978-3-662-53641-4_24}{doi:10.1007/978-3-662-53641-4\_24}.

\bibitem{cairney2026}
Max Cairney-Leeming, Simone Bombari, and Marco Mondelli.
A sharp transition in data reconstruction under differential privacy.
arXiv:2609.37344, 2026.
\url{https://arxiv.org/abs/2609.37344}.

\bibitem{canonne2022}
Cl\'ement L. Canonne, Gautam Kamath, and Thomas Steinke.
The discrete Gaussian for differential privacy.
\emph{Journal of Privacy and Confidentiality}, 12(1), 2022.
\href{https://doi.org/10.29012/jpc.784}{doi:10.29012/jpc.784}.

\bibitem{chen2023}
Wei-Ning Chen, Peter Kairouz, and Ayfer \"Ozg\"ur.
Breaking the communication-privacy-accuracy trilemma.
\emph{IEEE Transactions on Information Theory}, 69(2):1261--1281, 2023.
\href{https://doi.org/10.1109/TIT.2022.3218772}{doi:\nolinkurl{10.1109/TIT.2022.3218772}}.

\bibitem{duchirogers2019}
John Duchi and Ryan Rogers.
Lower bounds for locally private estimation via communication complexity.
In \emph{Proceedings of the Thirty-Second Conference on Learning Theory},
volume 99 of \emph{Proceedings of Machine Learning Research},
pages 1161--1191, 2019.
\url{https://proceedings.mlr.press/v99/duchi19a.html}.

\bibitem{dumer2004}
Ilya Dumer, Mark S. Pinsker, and Viacheslav V. Prelov.
On coverings of ellipsoids in Euclidean spaces.
\emph{IEEE Transactions on Information Theory}, 50(10):2348--2356, 2004.
\href{https://doi.org/10.1109/TIT.2004.834759}{doi:10.1109/TIT.2004.834759}.

\bibitem{girgis2020}
Antonious M. Girgis, Deepesh Data, Kamalika Chaudhuri, Christina Fragouli,
and Suhas N. Diggavi.
Successive refinement of privacy.
\emph{IEEE Journal on Selected Areas in Information Theory},
1(3):745--759, 2020.
\href{https://doi.org/10.1109/JSAIT.2020.3040403}{doi:10.1109/JSAIT.2020.3040403}.

\bibitem{gordon1987}
Y. Gordon, H. K\"onig, and C. Sch\"utt.
Geometric and probabilistic estimates for entropy and approximation numbers
of operators.
\emph{Journal of Approximation Theory}, 49(3):219--239, 1987.
\href{https://doi.org/10.1016/0021-9045(87)90100-6}{doi:10.1016/0021-9045(87)90100-6}.

\bibitem{hardt2010}
Moritz Hardt and Kunal Talwar.
On the geometry of differential privacy.
In \emph{Proceedings of the Forty-Second ACM Symposium on Theory of Computing},
pages 705--714. ACM, 2010.
\href{https://doi.org/10.1145/1806689.1806786}{doi:10.1145/1806689.1806786}.

\bibitem{hegazy2024}
Mahmoud Hegazy, R\'emi Leluc, Cheuk Ting Li, and Aymeric Dieuleveut.
Compression with exact error distribution for federated learning.
In \emph{Proceedings of the 27th International Conference on Artificial
Intelligence and Statistics}, volume 238 of \emph{Proceedings of Machine
Learning Research}, pages 613--621, 2024.
\url{https://proceedings.mlr.press/v238/hegazy24a.html}.

\bibitem{liu2024}
Yanxiao Liu, Wei-Ning Chen, Ayfer \"Ozg\"ur, and Cheuk Ting Li.
Universal exact compression of differentially private mechanisms.
In \emph{Advances in Neural Information Processing Systems},
volume 37, pages 91492--91531, 2024.
\url{https://arxiv.org/abs/2405.20782}.

\bibitem{luschgypages2008}
Harald Luschgy and Gilles Pag\`es.
Functional quantization rate and mean regularity of processes with an
application to L\'evy processes.
\emph{The Annals of Applied Probability}, 18(2):427--469, 2008.
\href{https://doi.org/10.1214/07-AAP459}{doi:10.1214/07-AAP459}.

\bibitem{nikolov2016}
Aleksandar Nikolov, Kunal Talwar, and Li Zhang.
The geometry of differential privacy: The small database and approximate cases.
\emph{SIAM Journal on Computing}, 45(2):575--616, 2016.
\href{https://doi.org/10.1137/130938943}{doi:10.1137/130938943}.

\bibitem{nikolov2024}
Aleksandar Nikolov and Haohua Tang.
General Gaussian noise mechanisms and their optimality for unbiased mean estimation.
In \emph{15th Innovations in Theoretical Computer Science Conference (ITCS 2024)},
volume 287 of \emph{Leibniz International Proceedings in Informatics},
pages 85:1--85:23. Schloss Dagstuhl--Leibniz-Zentrum f\"ur Informatik, 2024.
\href{https://doi.org/10.4230/LIPIcs.ITCS.2024.85}{doi:10.4230/LIPIcs.ITCS.2024.85}.

\bibitem{sarwate2014}
Anand D. Sarwate and Lalitha Sankar.
A rate-distortion perspective on local differential privacy.
In \emph{2014 52nd Annual Allerton Conference on Communication, Control, and Computing},
pages 903--908. IEEE, 2014.
\href{https://doi.org/10.1109/ALLERTON.2014.7028550}{doi:10.1109/ALLERTON.2014.7028550}.

\bibitem{shahmiri2023}
Ali Moradi Shahmiri, Chih Wei Ling, and Cheuk Ting Li.
Communication-efficient Laplace mechanism for differential privacy via
random quantization.
arXiv:2309.06982, 2023.
\url{https://arxiv.org/abs/2309.06982}.

\bibitem{zhu2018}
Yuancheng Zhu and John Lafferty.
Quantized minimax estimation over Sobolev ellipsoids.
\emph{Information and Inference: A Journal of the IMA}, 7(1):31--82, 2018.
\href{https://doi.org/10.1093/imaiai/iax007}{doi:10.1093/imaiai/iax007}.

\end{thebibliography}
\end{document}